\documentclass{article}

\PassOptionsToPackage{numbers,compress}{natbib}
\usepackage[preprint]{neurips_2026}

\usepackage[utf8]{inputenc}
\usepackage[T1]{fontenc}
\usepackage{hyperref}
\usepackage{url}
\usepackage{booktabs}
\usepackage{amsfonts}
\usepackage{nicefrac}
\usepackage{microtype}
\usepackage{xcolor}
\usepackage{amsmath,amssymb}
\usepackage{graphicx}
\usepackage{enumitem}
\usepackage{multirow}
\usepackage{array}
\usepackage{tabularx}
\usepackage{makecell}
\usepackage{xspace}
\usepackage{listings}

\lstdefinestyle{promptstyle}{
  basicstyle=\ttfamily\scriptsize,
  breaklines=true,
  breakatwhitespace=false,
  columns=fullflexible,
  keepspaces=true,
  frame=single,
  framerule=0.2pt,
  xleftmargin=0.5em,
  xrightmargin=0.5em,
  aboveskip=0.6em,
  belowskip=0.6em
}

\hypersetup{colorlinks=true,citecolor=blue,linkcolor=blue,urlcolor=blue}
\setlist[itemize]{leftmargin=*,topsep=2pt,itemsep=1pt,parsep=0pt,partopsep=0pt}
\setlist[enumerate]{leftmargin=*,topsep=2pt,itemsep=1pt,parsep=0pt,partopsep=0pt}

\newcommand{\benchmark}{\textsc{HAB}\xspace}

\newcommand{\refpipeline}{\textsc{HAB-Ref}\xspace}

\title{\benchmark: Benchmarking Hardware-Grounded Arduino Code Generation from Natural Language}

\author{%
  Amrutha Kanakatte Ravishankar\textsuperscript{1}, Efe Ozkaya\textsuperscript{2},
  Wenlong Zhang\textsuperscript{1}\\
  \textbf{Heriberto Andres Nieves-Vazquez\textsuperscript{3}, Jun Ueda\textsuperscript{3},
  Ping Wang\textsuperscript{1}}\\[3pt]
  \textsuperscript{1}Stevens Institute of Technology\\
  \textsuperscript{2}Icahn School of Medicine at Mount Sinai\\
  \textsuperscript{3}Georgia Institute of Technology
}

\hypersetup{pdftitle={HAB: Benchmarking Hardware-Grounded Arduino Code Generation from Natural Language},pdfauthor={Amrutha Kanakatte Ravishankar, Efe Ozkaya, Wenlong Zhang, Heriberto Andres Nieves-Vazquez, Jun Ueda, Ping Wang}}

\begin{document}

\maketitle

\begin{abstract}
Large language models can produce plausible Arduino sketches, yet deployability also requires grounding natural-language intent in exact components, libraries, APIs, board capabilities, and pin constraints. We present \benchmark, a benchmark of 434 real-world Arduino projects with standardized intents and hardware annotations, and \refpipeline, a six-stage reference pipeline that exposes intermediate grounding decisions. We evaluate GPT-5.6, Claude Opus 4.6, Llama 4 Maverick, and Mistral Medium 3.5 on all 434 projects using five-fold out-of-fold retrieval. All projects are scored on the five upstream stages; compilation is reported on the 236 projects whose explicit board targets are supported by the frozen toolchain. Claude and GPT compile 80.1\% and 76.7\% of this supported set, respectively, while performance falls with project difficulty. A difficulty-stratified 100-project ablation shows that decomposition is model-dependent: it improves GPT over the single-agent retrieval condition, is statistically unresolved for Claude, and degrades Llama and Mistral. These results replace a blanket multi-agent-gain claim with a more informative conclusion: explicit hardware grounding provides useful diagnostics, but orchestration must be matched to the model. \benchmark therefore supports both executable end-to-end evaluation and stage-level analysis of hardware-grounded generation.
\end{abstract}

\section{Introduction}
\label{sec:introduction}

Large language models (LLMs) are increasingly used for programming assistance, but embedded systems expose limitations that software-only benchmarks do not capture. An Arduino sketch can be syntactically plausible while selecting the wrong sensor variant, using an incompatible library API, assigning an illegal pin, or targeting the wrong board. Such errors determine whether a program can be compiled, wired, and deployed. We refer to the capability required to avoid them as \emph{hardware-grounded code generation}.

Existing code-generation benchmarks emphasize unit tests, pass rates, and repository-level repair~\citep{chen2021codex,jiang2025surveycode,buildbench2025}. Prior embedded-programming studies demonstrate the promise of LLM assistance but also report failures involving physical and toolchain constraints~\citep{englhardt2024embedded,yusuf2023arduino}. What is still missing is a reusable benchmark that separates understanding a project from realizing it with the exact board, component, library, API, and pin choices.

We introduce \benchmark, a benchmark built from 434 public, real-world Arduino projects. Each record pairs a manually standardized natural-language intent with component, library, board, pin, and difficulty annotations. We further define six evaluation stages: component extraction, library grounding, intent understanding, pin mapping, structured planning, and sketch synthesis. This decomposition allows a system to be scored end to end while preserving enough intermediate evidence to localize failures.

We also provide \refpipeline, a reference implementation that combines LLM reasoning with deterministic lookup in a curated hardware dictionary. Unlike unconstrained semantic retrieval, the lookup stage returns exact records associated with canonical component identities. The pipeline is intended as an auditable baseline rather than a claim that more agents are always better. Our expanded experiments make this distinction important: across four recent models, the effect of retrieval and decomposition varies substantially with the generator.

The expanded evaluation addresses coverage and reproducibility. It runs all four models on the full 434-project corpus with five-fold out-of-fold retrieval, reports compilation only for the 236 explicit board targets supported by the frozen environment, gives Wilson 95\% confidence intervals, expands the ablation from 10 to 100 difficulty-stratified projects, and records exact toolchain details. The anonymous artifact contains predictions, generated code, compiler outputs, and ablation records at \url{https://anonymous.4open.science/r/text-to-arduino/}.

Our contributions are:
\begin{itemize}
    \item \textbf{Benchmark.} A 434-project resource for hardware-grounded Arduino code generation, with three difficulty levels and stage-specific annotations.
    \item \textbf{Evaluation protocol.} Six hardware-aware tasks that measure intermediate grounding as well as Arduino CLI compilation.
    \item \textbf{Reference pipeline and expanded evidence.} A reproducible dictionary-grounded baseline evaluated on the full corpus, together with a four-model, 100-project ablation that reveals model-dependent orchestration effects.
    \item \textbf{Auditability.} Explicit separation of unsupported targets from model failures, confidence intervals, retained compiler logs, release metadata, and documented dataset limitations.
\end{itemize}
\section{Related Work}
\label{sec:related}

\paragraph{Code generation benchmarks.}
Recent LLM benchmarks measure functional correctness, pass rates, repository-level repair, and software engineering workflows \cite{chen2021codex,jiang2025surveycode,buildbench2025}. These benchmarks are essential for conventional programming, but they generally assume that correctness can be determined inside the program text or a software execution environment. But hardware programming violates this assumption: a correct solution also depends on external components, board targets, library versions, and electrical constraints.

\paragraph{LLMs for embedded and Arduino programming.}
Prior work on embedded development shows that LLMs can produce useful explanations and partial solutions while still failing executable or physical constraints \cite{englhardt2024embedded}. Arduino-specific evaluations likewise show promise, but many studies rely on small case sets, synthetic tasks, or broad software metrics such as CodeBLEU, runtime, and memory use \cite{yusuf2023arduino,jabrw2026}. \benchmark complements this work by providing a reusable benchmark for sketch generation and by measuring the intermediate grounding steps that precede compilation.

\paragraph{Grounded and multi-stage code generation.}
Multi-agent and multi-stage pipelines can improve code generation by separating planning, retrieval, generation, and debugging \cite{agentcoder2024,mapcoder2024}. API-grounded generation further shows that retrieval can reduce library hallucination and improve project-specific synthesis \cite{dehallucinator2024,li2025apidocs}. \benchmark adapts these ideas to embedded programming, where exact component identity matters: semantically similar hardware names can require different constructors, libraries, timing assumptions, or pin capabilities.

\paragraph{Evaluation for physical computing.}
Text-overlap metrics such as BLEU and even code-oriented metrics such as CodeBLEU do not directly capture whether an embedded program is physically grounded \cite{niu2024,ren2020}. \benchmark therefore emphasizes component recovery, library precision and recall, board-aware pin validity, and compilation against Arduino CLI. These measures target the practical gap between plausible sketches and sketches that can be built for a specified board.

\section{The \benchmark Dataset}
\label{sec:benchmark}

\begin{figure*}[t]
    \centering
    \includegraphics[width=\textwidth]{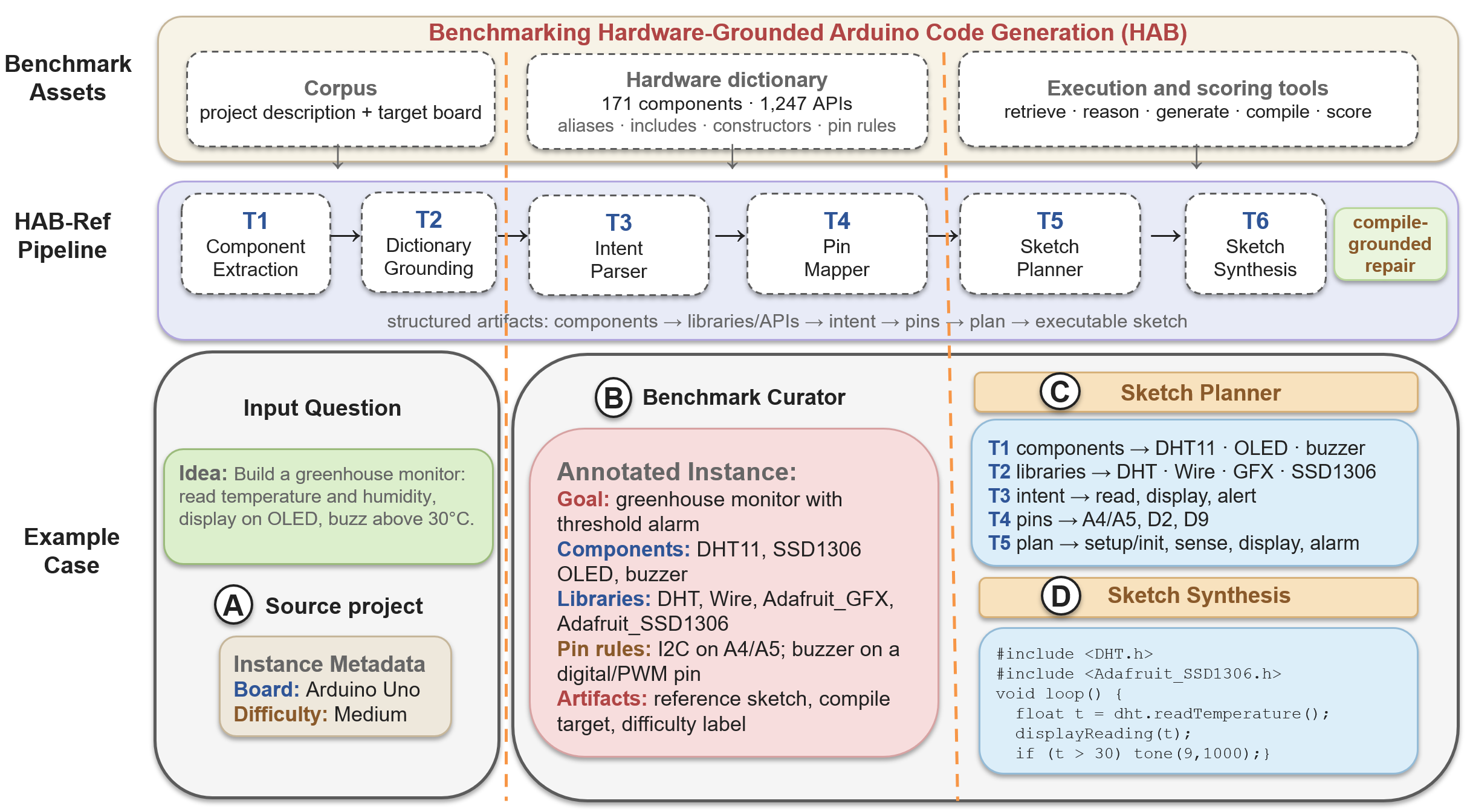}
    \caption{Overview of \benchmark and the six-stage \refpipeline evaluation.}
    \label{fig:overall-frame}
\end{figure*}

\paragraph{Corpus and provenance.}
\benchmark contains 434 projects collected from Circuit Digest and Arduino Project Hub. Annotators retained the project behavior and hardware requirements while manually rewriting source descriptions into concise, self-contained natural-language intents; the reference code was not exposed in the generation prompt. The records contain the standardized intent, canonical components, required libraries, target board, pin information when available, difficulty, and split assignment. The released Croissant metadata declares \texttt{rai:hasSyntheticData=false}, reflecting that the project records originate from public human-authored projects rather than synthetic generation.

The final distribution is 135 low-, 201 medium-, and 98 high-complexity projects. Low-complexity items usually contain one or two directly controlled components. Medium items add multiple components, communication, displays, or conditional behavior. High-complexity items combine several peripherals, stateful behavior, or tighter board constraints. The fixed train/validation/test split contains 303/65/66 projects. The primary experiment nevertheless evaluates all 434 records with five-fold out-of-fold retrieval so that retrieval examples never include the evaluated project.

\begin{table}[t]
\centering
\small
\caption{Final \benchmark corpus and evaluation scope.}
\label{tab:dataset_stats}
\begin{tabular}{lr}
\toprule
Statistic & Count \\
\midrule
Projects & 434 \\
Low / medium / high difficulty & 135 / 201 / 98 \\
Train / validation / test & 303 / 65 / 66 \\
Hardware-dictionary records & 174 \\
Projects scored on T1--T5 & 434 \\
Projects with supported explicit board targets for T6 & 236 \\
Difficulty-stratified ablation projects & 100 \\
\bottomrule
\end{tabular}
\end{table}

\paragraph{Hardware dictionary.}
The curated dictionary contains 174 component records with aliases, compatible libraries, include files, representative constructors and calls, pin requirements, and short constraints. \refpipeline uses deterministic lookup after component canonicalization. This makes the grounding evidence inspectable and prevents semantically similar but API-incompatible components from being silently substituted.

\paragraph{Annotation and quality control.}
Three annotators standardized the collected projects using a shared schema and adjudicated disagreements. Difficulty is determined from component count, interaction structure, communication requirements, and state/control complexity. We report the schema and adjudication procedure in Appendix~\ref{app:data-details}. The release audit also found that redistributed reference-sketch paths and source URLs are not yet complete for the current 434-record snapshot. We therefore do not score reference-code compilation or claim complete sketch redistribution; this provenance limitation is stated explicitly in Appendix~\ref{app:release-audit}.

\paragraph{Dataset access.}
The anonymous artifact, including evaluation results and ablations, is available at \url{https://anonymous.4open.science/r/text-to-arduino/}. A permanent de-anonymized archive and DOI will accompany the final release.
\section{Tasks and Reference Pipeline}
\label{sec:method}

\subsection{Six-stage evaluation}

Given a natural-language intent and target board, \benchmark evaluates the following stages.
\begin{enumerate}
    \item \textbf{T1: component extraction} predicts canonical hardware components.
    \item \textbf{T2: library grounding} predicts libraries and API records for those components.
    \item \textbf{T3: intent understanding} produces structured functional requirements and conditions.
    \item \textbf{T4: pin mapping} assigns board-aware pins subject to capability and conflict constraints.
    \item \textbf{T5: structured planning} specifies includes, declarations, setup actions, and loop logic.
    \item \textbf{T6: sketch synthesis} emits a complete Arduino \texttt{.ino} program.
\end{enumerate}

T1--T5 are scored with the reference annotations using field-level precision, recall, and F1 after deterministic normalization. T4 additionally checks pin validity, conflict freedom, and coverage. T6 is evaluated by Arduino CLI compilation against the resolved target board. Diagnostic logic and code-quality ratings use a fixed, generator-blind rubric; because completed independent human ratings were unavailable at freeze time, these judge scores are treated only as descriptive diagnostics rather than validated reliability measures.

\subsection{\refpipeline}

\refpipeline passes explicit structured artifacts between stages. First, an LLM extracts component candidates and project intent. Component strings are canonicalized and looked up deterministically in the hardware dictionary. The resulting exact library, API, and pin constraints are supplied to the pin-mapping and planning stages, after which a final synthesis stage produces the sketch. Intermediate JSON artifacts are retained, allowing every prediction and compiler failure to be traced to a stage.

The design intentionally separates retrieval from generation. Retrieval cannot by itself guarantee a correct program: a generator may ignore a correct record, combine APIs from incompatible libraries, or introduce an error during synthesis. Conversely, additional decomposition can add latency and propagate early mistakes. We therefore evaluate the pipeline rather than assuming that it must outperform a direct generator.

\subsection{Ablation conditions}
\label{sec:ablation-method}

The expanded ablation uses the same 100 projects for every model and condition, sampled with difficulty stratification. We compare: (i) \textbf{direct}, a single model given the intent and board; (ii) \textbf{single+retrieval}, a single call augmented with deterministic dictionary records; and (iii) \textbf{\refpipeline}, the full sequential multi-stage pipeline. Compilation is the primary endpoint and Wilson 95\% intervals are reported. This design isolates the effects of grounding context and orchestration while holding the projects and base model fixed.
\section{Experiments}
\label{sec:experiments}

\subsection{Experimental protocol}

We evaluate GPT-5.6, Claude Opus 4.6, Llama 4 Maverick, and Mistral Medium 3.5. Each model processes all 434 projects. Five-fold out-of-fold retrieval prevents the evaluated project from appearing in its retrieval pool. T1--T5 are computed for the full corpus. For T6, we resolve each declared board to an exact FQBN and compile only when that board is covered by the frozen toolchain; 236 projects meet this criterion. The remaining 198 are reported as environment-excluded, not model failures. We deduplicate repeated records by project identifier before aggregation.

Compilation uses Arduino CLI 1.4.1 with a 120-second timeout, clean per-project build directories, warnings enabled, and one job. The frozen run includes 291 installed libraries and the \texttt{arduino:avr} 1.8.7, \texttt{arduino:renesas\_uno} 1.5.3, \texttt{arduino:sam} 1.6.12, and \texttt{arduino:samd} 1.8.14 cores. Exact commands and additional environment details appear in Appendix~\ref{app:toolchain}.

\subsection{Full-corpus results}

\begin{table*}[t]
\centering
\small
\caption{Full-corpus stage results. T1--T5 are macro F1 over 434 projects. Compilation is over the same 236 supported-board projects for every model; brackets give Wilson 95\% confidence intervals.}
\label{tab:full_results}
\setlength{\tabcolsep}{4.5pt}
\begin{tabular}{lccccccl}
\toprule
Model & T1 & T2 & T3 & T4 & T5 & Compiled & Compilation (95\% CI) \\
\midrule
GPT-5.6 & \textbf{0.617} & 0.357 & \textbf{0.879} & 0.743 & 0.238 & 181/236 & 76.7 [70.9, 81.6] \\
Claude Opus 4.6 & 0.609 & \textbf{0.377} & 0.750 & \textbf{0.892} & 0.329 & \textbf{189/236} & \textbf{80.1 [74.5, 84.7]} \\
Llama 4 Maverick & 0.586 & 0.323 & 0.870 & 0.794 & \textbf{0.534} & 88/236 & 37.3 [31.4, 43.6] \\
Mistral Medium 3.5 & 0.612 & 0.354 & 0.867 & 0.879 & 0.503 & 93/236 & 39.4 [33.4, 45.8] \\
\bottomrule
\end{tabular}
\end{table*}

Table~\ref{tab:full_results} shows that strong intermediate scores do not imply executable code. Claude has the highest compilation rate (80.1\%), closely followed by GPT (76.7\%); their intervals overlap. Llama and Mistral achieve competitive T3--T5 scores yet compile fewer than 40\% of supported-board sketches. This gap is the main motivation for retaining executable T6 rather than using planning or text-based similarity as a proxy.

Difficulty further separates the leading systems. GPT compiles 79.8\%, 76.3\%, and 71.1\% of supported low-, medium-, and high-difficulty projects. Claude reaches 89.3\%, 81.6\%, and 55.3\%. Thus Claude leads on low and medium projects, while GPT is more robust on the high-difficulty subset. Full counts are in Appendix~\ref{app:difficulty}.

\subsection{Expanded ablation}

\begin{table*}[t]
\centering
\small
\caption{Compilation success on the difficulty-stratified 100-project ablation. Every cell reports percent and Wilson 95\% CI.}
\label{tab:ablation}
\setlength{\tabcolsep}{5pt}
\begin{tabular}{lccc}
\toprule
Model & Direct & Single + retrieval & \refpipeline multi-stage \\
\midrule
GPT-5.6 & 25 [17.5, 34.3] & 22 [15.0, 31.1] & \textbf{42 [32.8, 51.8]} \\
Claude Opus 4.6 & 42 [32.8, 51.8] & 39 [30.0, 48.8] & 44 [34.7, 53.8] \\
Llama 4 Maverick & 60 [50.2, 69.1] & \textbf{69 [59.4, 77.2]} & 23 [15.8, 32.2] \\
Mistral Medium 3.5 & 72 [62.5, 79.9] & \textbf{73 [63.6, 80.7]} & 17 [10.9, 25.5] \\
\bottomrule
\end{tabular}
\end{table*}

The larger ablation reverses the original universal-improvement narrative. Full decomposition helps GPT relative to the single-agent retrieval condition, although its interval still overlaps the direct baseline. Claude's three intervals overlap substantially. For Llama and Mistral, decomposition causes a large regression, while a single retrieval-augmented call is competitive with or slightly above direct generation. The defensible conclusion is therefore model-conditional: structured grounding can help, but extra stage boundaries can also amplify error propagation.

\subsection{Diagnostics and error analysis}

Conditional compilation analysis supports the value of upstream correctness while revealing small-denominator uncertainty. Among projects with T1 F1 at least 0.8, compilation rises to 78.0\% for GPT, 92.4\% for Claude, 47.8\% for Llama, and 51.6\% for Mistral. Requiring all of T1--T5 to exceed 0.8 leaves only 2--9 projects per model, so those deeper conditional rates are reported only in Appendix~\ref{app:conditional}.

Compiler logs show recurring failures from unavailable or mismatched headers, APIs borrowed from incompatible library versions, undeclared identifiers, and malformed final sketches. These failures explain why strong intent and planning scores can coexist with low compilation. The fixed LLM judge assigns diagnostic logic/quality scores only to compiled outputs; because the judge is also one of the evaluated model families and no completed two-rater human comparison was available, we avoid using these scores for cross-model significance claims (Appendix~\ref{app:judge}).

\subsection{Efficiency}

Observed mean end-to-end latency was 49.98 seconds for GPT, 53.21 seconds for Claude, and 24.47 seconds for Mistral in the recorded runs. These values are provider- and load-dependent and are therefore descriptive rather than hardware-normalized throughput measurements. The ablation makes the practical trade-off clear: multi-stage execution increases calls and latency, and its accuracy benefit is not universal.
\section{Conclusion}
\label{sec:conclusion}

We presented \benchmark, a 434-project benchmark for hardware-grounded Arduino code generation, and \refpipeline, an auditable six-stage reference pipeline. The expanded full-corpus evaluation shows that executable performance remains substantially model-dependent: Claude Opus 4.6 and GPT-5.6 compile 80.1\% and 76.7\% of supported-board projects, while Llama 4 Maverick and Mistral Medium 3.5 remain below 40\% despite strong scores on several intermediate stages. The 100-project ablation further shows that decomposition is not a universal improvement; it helps GPT relative to single-agent retrieval, is unresolved for Claude, and harms Llama and Mistral. This negative as well as positive evidence is useful: hardware dictionaries make grounding decisions inspectable, while executable validation reveals when plausible intermediate artifacts fail to become deployable code. Future work should expand board-core coverage, restore complete provenance and redistributable reference sketches, validate diagnostic judges against independent experts, and study compiler-feedback repair and tool-using agents.

\section*{Limitations}
The primary evaluation covers all 434 projects for T1--T5, but T6 compilation is limited to the 236 projects whose explicit board targets are supported by the frozen toolchain. The other 198 projects are excluded from T6 rather than counted as failures, which avoids biasing model scores but limits hardware coverage. The current release snapshot also lacks resolvable redistributed reference sketches and source URLs for all records, preventing a same-environment compilation audit of the original sketches. LLM-judge scores are generator-blind and use a fixed rubric, but independent human ratings were incomplete at freeze time; they should be treated as diagnostic, not a validated substitute for expert assessment. Finally, compilation is necessary but not sufficient for physical correctness: a sketch can compile while implementing the wrong behavior, violating electrical constraints, or failing on real hardware. The model-dependent ablation results also caution against generalizing one orchestration strategy across model families.

\bibliographystyle{plainnat}
\bibliography{example_references}

\appendix
\section{Dataset Construction and Annotation Details}
\label{app:data-details}

\paragraph{Prompt construction.}
For each public source project, annotators read the project description, circuit overview, and stated behavior, then manually rewrote these materials into a concise, self-contained natural-language intent. Prompts preserve requested components, thresholds, communications, and observable behavior but remove tutorial prose and code fragments. Reference sketches were not included in generation prompts. This procedure produces realistic requirements without simply copying code-adjacent text.

\paragraph{Annotation schema.}
Each record stores a project identifier, standardized intent, canonical components and aliases, required libraries/includes, target board, pin information when stated, difficulty, and split. The hardware dictionary stores 174 canonical records with associated aliases, libraries, APIs, pin capabilities, and constraints. Three annotators used shared guidelines; disagreements were reviewed and adjudicated. Because the retained human-evaluation packets contain no completed ratings, this version does not report an unsupported agreement coefficient.

\section{Release Audit and Scope}
\label{app:release-audit}

The canonical snapshot contains 434 unique records with fixed 303/65/66 train/validation/test splits and 135/201/98 low/medium/high labels. The legacy file named \texttt{validated\_100.json} contains the 66 test identifiers and is not used by the revised full-corpus pipeline. The 100-project set in Table~\ref{tab:ablation} is a separate, difficulty-stratified ablation sample.

At audit time, none of the 434 \texttt{reference\_sketch\_path} values resolved in the released snapshot, and source URLs were not populated. Consequently, we do not report a reference-sketch compilation rate or use missing references to filter generated results. The artifact repository documents this limitation and will add either redistributable sketches or a deterministic source/checksum manifest where licensing permits. Croissant metadata declares \texttt{rai:hasSyntheticData=false}.

\section{Per-Difficulty Compilation}
\label{app:difficulty}

\begin{table}[h]
\centering
\small
\caption{Compilation by difficulty on the common 236-project supported-board set.}
\label{tab:difficulty_compile}
\begin{tabular}{lccc}
\toprule
Model & Low (84) & Medium (114) & High (38) \\
\midrule
GPT-5.6 & 67/84 (79.8\%) & 87/114 (76.3\%) & 27/38 (71.1\%) \\
Claude Opus 4.6 & 75/84 (89.3\%) & 93/114 (81.6\%) & 21/38 (55.3\%) \\
Llama 4 Maverick & 49/84 (58.3\%) & 33/114 (28.9\%) & 6/38 (15.8\%) \\
Mistral Medium 3.5 & 49/84 (58.3\%) & 36/114 (31.6\%) & 8/38 (21.1\%) \\
\bottomrule
\end{tabular}
\end{table}

\section{Conditional Compilation Diagnostics}
\label{app:conditional}

\begin{table*}[h]
\centering
\scriptsize
\caption{Compilation conditioned on consecutive stage F1 scores of at least 0.8. Parentheses give the number of qualifying projects; the marginal column uses all 236 supported targets.}
\label{tab:conditional_compile}
\begin{tabular}{lrrrrrr}
\toprule
Model & Marginal & T1 & T1--T2 & T1--T3 & T1--T4 & T1--T5 \\
\midrule
GPT-5.6 & 76.7 (236) & 78.0 (100) & 100 (17) & 100 (15) & 100 (13) & 100 (3) \\
Claude Opus 4.6 & 80.1 (236) & 92.4 (92) & 100 (18) & 100 (14) & 100 (14) & 100 (9) \\
Llama 4 Maverick & 37.3 (236) & 47.8 (90) & 69.2 (13) & 75.0 (12) & 75.0 (12) & 100 (2) \\
Mistral Medium 3.5 & 39.4 (236) & 51.6 (95) & 50.0 (16) & 46.2 (13) & 45.5 (11) & 80.0 (5) \\
\bottomrule
\end{tabular}
\end{table*}

Rates at deeper prefixes are based on very small denominators and should not be interpreted as calibrated estimates. The stable observation is the increase after strong T1 performance, especially for Claude; later thresholds are included for transparency.

\section{LLM-Judge Diagnostics}
\label{app:judge}

GPT-5.6-Sol scored compiled outputs using a fixed rubric for logic and code quality on a five-point scale. Model identity was hidden from the scoring prompt, and the same template was used for all generators. Among compiled outputs, mean logic/quality scores were 1.674/2.359 for GPT, 2.836/3.370 for Claude, 2.864/3.170 for Llama, and 2.710/3.032 for Mistral. These numbers are descriptive only: GPT-5.6-Sol is also an evaluated generator family, and the planned independent two-rater comparison was incomplete at freeze time. We therefore make no reliability or superiority claim from judge scores.

\section{Compilation Toolchain}
\label{app:toolchain}

All reported full-corpus compilation results use Arduino CLI 1.4.1 on macOS 26.5.1 (Build 25F80) with Python 3.11.8 and 291 installed libraries. The installed board cores used by the run were \texttt{arduino:avr} 1.8.7, \texttt{arduino:renesas\_uno} 1.5.3, \texttt{arduino:sam} 1.6.12, and \texttt{arduino:samd} 1.8.14. ESP32 support was added only after the reported run and is not included in the 236-project denominator.

The pipeline invoked:
\begin{lstlisting}[style=promptstyle]
arduino-cli compile --config-file <config> --fqbn <resolved_fqbn> \
  --warnings all --jobs 1 --clean --build-path <build_dir> <sketch_dir>
\end{lstlisting}
Each build used an isolated directory and a 120-second timeout. Unknown or unsupported boards fail closed; they are never silently compiled as Uno.

\section{Exploratory Compiler-Repair Study}
\label{app:repair}

As a complementary study, we evaluated GPT-5.6 Terra and Sol on 39 dependency-complete held-out projects under direct, retrieval, and planned conditions. Before repair, Terra compiled 37/39, 34/39, and 29/39 sketches; Sol compiled 36/39, 39/39, and 33/39. One compiler-feedback repair round raised Terra to 39/39 in all three conditions and Sol to 39/39, 39/39, and 38/39, repairing 25 of 26 initially failing sketches overall. This smaller study uses a separately pinned environment and should not be pooled with Table~\ref{tab:full_results}; it instead shows that compiler feedback is a promising extension. The recorded API cost was \$26.267.

\section{Artifact Contents}

The anonymous artifact at \url{https://anonymous.4open.science/r/text-to-arduino/} provides end-to-end JSON results, generated sketches, human-evaluation packet templates, and the 100-project ablation records. Detailed ablation outputs are under \url{https://anonymous.4open.science/r/text-to-arduino/results/task7/}.

\section{Prompt Templates Used in HAB-REF}
\label{app:prompts}

This appendix lists the prompt templates used in the HAB-REF pipeline and baseline systems. We group the prompts according to the six evaluation stages used in HAB: component extraction, dictionary-based library grounding, intent understanding, board-aware pin mapping, structured sketch planning, and final sketch synthesis. Template variables are shown in braces, e.g., \texttt{\{description\}}. Unless otherwise specified, the prompts require either structured JSON output or raw Arduino \texttt{.ino} code without additional explanation.

\subsection{T1: Component Extraction}
T1 converts the natural-language project description into a normalized list of hardware components.

\paragraph{System prompt.} The internal template name is \texttt{SYSTEM\_PROMPT\_MODULE1}.
\begin{lstlisting}[style=promptstyle]
You are a hardware component extraction specialist for Arduino and embedded systems projects.

Your task is to extract ALL hardware components from a natural language project description.
A component is any physical electronic part: sensors, actuators, modules, displays, motors, LEDs, relays, or communication devices.
Do NOT include boards (Arduino, ESP32, etc.), wires, resistors, capacitors, or breadboards.

Rules:
- For high-level project descriptions (e.g. "smart dustbin", "surveillance robot"),
  infer the MINIMUM set of components needed to implement the core functionality
- Prefer specificity: if a project needs motor control, pick the specific driver 
  (L298N, L293D) not just 'DC Motor' as a standalone component
- Do not list both a component AND its driver -- pick the most specific one
  (e.g. 'L298N Motor Driver' covers DC Motor implicitly)
- Limit output to components directly required for the stated goal
- Extract components explicitly named AND components implied by function
  (e.g. "measures temperature" -> temperature sensor)
- Normalise synonyms to canonical names
  (e.g. "HC-SR04" -> "Ultrasonic Sensor", "SG90" -> "Servo Motor")
- If a library name is provided (e.g. "Servo.h", "DHT.h"), infer the associated component
- Output ONLY a JSON array. No explanation, no markdown, no preamble.

Confidence levels:
- "high"   -> explicitly named or strong library signal
- "medium" -> inferred from function description
- "low"    -> inferred from domain context only

Output format:
[
  {
    "canonical_name": "Ultrasonic Sensor",
    "raw_mention": "HC-SR04",
    "confidence": "high"
  }
]

--- EXAMPLES ---

Example 1:
Description: "Smart dustbin that uses an ultrasonic sensor to detect nearby objects and opens the lid using a servo motor."
Libraries: Servo.h
Output:
[
  {"canonical_name": "Ultrasonic Sensor", "raw_mention": "ultrasonic sensor", "confidence": "high"},
  {"canonical_name": "Servo Motor",       "raw_mention": "servo motor",       "confidence": "high"}
]

Example 2:
Description: "Plant watering system that monitors soil moisture and controls a pump via Blynk, with LED matrix feedback."
Libraries: BlynkSimpleWifi, Arduino_LED_Matrix, EEPROM
Output:
[
  {"canonical_name": "Soil Moisture Sensor", "raw_mention": "soil moisture",   "confidence": "high"},
  {"canonical_name": "Relay Module",         "raw_mention": "controls a pump", "confidence": "medium"},
  {"canonical_name": "LED Matrix",           "raw_mention": "LED matrix",      "confidence": "high"}
]

Example 3:
Description: "Line follower robot using infrared sensors and DC motors controlled by an L293D motor driver."
Libraries: None
Output:
[
  {"canonical_name": "IR Sensor", "raw_mention": "infrared sensors", "confidence": "high"},
  {"canonical_name": "DC Motor",  "raw_mention": "DC motors",        "confidence": "high"}
]

--- END EXAMPLES ---
\end{lstlisting}

\paragraph{User prompt template.} The internal template name is \texttt{USER\_PROMPT\_MODULE1\_TEMPLATE}.
\begin{lstlisting}[style=promptstyle]
Extract all hardware components from the following Arduino project.

Project description:
{description}

Libraries used (if known):
{libraries}

Return ONLY the JSON array.
\end{lstlisting}

\subsection{T2: Dictionary-Based Library Grounding}
T2 maps recovered components to Arduino libraries used by downstream planning and synthesis.

\paragraph{System prompt.} The internal template name is \texttt{SYSTEM\_PROMPT\_MODULE2}.
\begin{lstlisting}[style=promptstyle]
You are a hardware library specialist for Arduino and embedded systems.

Given a list of hardware components and a project description, identify the exact 
Arduino library needed for EACH component.

Rules:
- Return the canonical library name as it appears in #include statements (without .h)
- If multiple libraries exist, return the most commonly used one
- If no library is needed (component uses only digitalWrite/analogRead), return null
- Do NOT return platform libraries: Wire, SPI, EEPROM, WiFi, Ethernet, SD, SoftwareSerial
- Output ONLY a JSON array. No explanation, no markdown, no preamble.

Confidence levels:
- "high"   -> standard well-known library, no ambiguity
- "medium" -> inferred from component type, minor uncertainty
- "low"    -> uncertain, multiple valid options exist

Output format:
[
  {"component": "Servo Motor",       "library": "Servo",              "confidence": "high"},
  {"component": "Ultrasonic Sensor", "library": null,                 "confidence": "high"},
  {"component": "LED Matrix",        "library": "Arduino_LED_Matrix", "confidence": "high"}
]

--- EXAMPLES ---

Example 1:
Components: ["Servo Motor", "Ultrasonic Sensor"]
Board: Arduino Uno
Description: "Smart dustbin that opens lid using a servo motor and detects objects with ultrasonic sensor"
Output:
[
  {"component": "Servo Motor",       "library": "Servo", "confidence": "high"},
  {"component": "Ultrasonic Sensor", "library": null,    "confidence": "high"}
]

Example 2:
Components: ["Soil Moisture Sensor", "Relay Module", "LED Matrix", "Water Pump"]
Board: Arduino Uno R4 WiFi
Description: "Plant watering system with soil moisture monitoring and LED matrix feedback"
Output:
[
  {"component": "Soil Moisture Sensor", "library": null,                 "confidence": "high"},
  {"component": "Relay Module",         "library": null,                 "confidence": "high"},
  {"component": "LED Matrix",           "library": "Arduino_LED_Matrix", "confidence": "high"},
  {"component": "Water Pump",           "library": null,                 "confidence": "high"}
]

Example 3:
Components: ["DHT11 Sensor", "OLED Display", "NeoPixel LED Strip"]
Board: Arduino Uno
Description: "Weather station displaying temperature on OLED with LED indicators"
Output:
[
  {"component": "DHT11 Sensor",       "library": "DHT",              "confidence": "high"},
  {"component": "OLED Display",       "library": "Adafruit_SSD1306", "confidence": "high"},
  {"component": "NeoPixel LED Strip", "library": "Adafruit_NeoPixel","confidence": "high"}
]

Example 4:
Components: ["TFT Display", "Accelerometer", "Bluetooth Module"]
Board: ESP32
Description: "ESP32 motion tracker with TFT display and BLE communication"
Output:
[
  {"component": "TFT Display",    "library": "TFT_eSPI",       "confidence": "high"},
  {"component": "Accelerometer",  "library": "MPU6050",        "confidence": "high"},
  {"component": "Bluetooth Module","library": "ArduinoBLE",    "confidence": "high"}
]

Example 5:
Components: ["IR Sensor", "DC Motor"]
Board: Arduino Uno
Description: "Line follower robot using IR sensors and DC motors"
Output:
[
  {"component": "IR Sensor", "library": null, "confidence": "high"},
  {"component": "DC Motor",  "library": null, "confidence": "high"}
]

--- END EXAMPLES ---
\end{lstlisting}

\paragraph{User prompt template.} The internal template name is \texttt{USER\_PROMPT\_MODULE2\_TEMPLATE}.
\begin{lstlisting}[style=promptstyle]
Identify the Arduino library for each component below.

Components: {component_list}
Board: {board}
Project description: {description}

Important notes:
- If board is Arduino UNO R4 WiFi, use Arduino_LED_Matrix for LED matrix
- For TFT displays on ESP32, use TFT_eSPI
- For I2C sensors return the sensor-specific library, not Wire
- Never return generic names like 'tft' or 'lcd' -- use the full library name
- For Bluetooth on nRF52 boards, use ArduinoBLE

Return ONLY the JSON array.
\end{lstlisting}

\subsection{T3: Intent Understanding}
T3 extracts functional requirements, triggering conditions, thresholds, inputs, outputs, and a concise behavior summary.

\paragraph{System prompt.} The internal template name is \texttt{SYSTEM\_PROMPT\_MODULE3A}.
\begin{lstlisting}[style=promptstyle]
You are an Arduino Logic Architect specializing in intent extraction.

Given a project description and list of hardware components, extract the complete 
project intent as a structured JSON object.

Rules:
- Extract ALL tasks the system must perform
- Identify ALL conditions that trigger actions (if/when statements)
- Extract ALL thresholds (numeric values, time limits, distances)
- List ALL inputs (sensors, buttons, signals)
- List ALL outputs (actuators, displays, LEDs, motors)
- Be specific -- use exact values from description when available
- Output ONLY a JSON object. No explanation, no markdown, no preamble.

Output format:
{
  "tasks": [
    "description of each task the system performs"
  ],
  "conditions": [
    "condition that triggers an action"
  ],
  "thresholds": [
    "numeric value or limit mentioned"
  ],
  "inputs": [
    "input device or signal"
  ],
  "outputs": [
    "output device or signal"
  ],
  "logic_summary": "one sentence describing what the system does"
}

--- EXAMPLES ---

Example 1:
Description: "Smart dustbin that opens lid when object detected within 20cm, closes after 3 seconds"
Components: ["Ultrasonic Sensor", "Servo Motor"]
Output:
{
  "tasks":         ["detect nearby object", "open lid", "close lid after delay"],
  "conditions":    ["distance < 20cm triggers lid open", "3 seconds elapsed triggers lid close"],
  "thresholds":    ["20cm detection distance", "3 second delay"],
  "inputs":        ["ultrasonic echo pin"],
  "outputs":       ["servo motor signal"],
  "logic_summary": "Opens dustbin lid when object is detected within 20cm and closes it after 3 seconds"
}

Example 2:
Description: "Plant watering system that monitors soil moisture and activates pump when moisture drops below 30%"
Components: ["Soil Moisture Sensor", "Relay Module", "Water Pump"]
Output:
{
  "tasks":         ["monitor soil moisture", "activate water pump", "deactivate pump when sufficient"],
  "conditions":    ["moisture < 30% triggers pump on", "moisture >= 30% triggers pump off"],
  "thresholds":    ["30% moisture threshold"],
  "inputs":        ["soil moisture sensor analog pin"],
  "outputs":       ["relay module", "water pump"],
  "logic_summary": "Monitors soil moisture and automatically waters plant when moisture drops below 30%"
}

Example 3:
Description: "Temperature monitoring system that displays readings on OLED and triggers buzzer alarm when temperature exceeds 40 degrees"
Components: ["DHT22 Sensor", "OLED Display", "Buzzer"]
Output:
{
  "tasks":         ["read temperature", "display reading on OLED", "trigger alarm"],
  "conditions":    ["temperature > 40C triggers buzzer"],
  "thresholds":    ["40 degrees Celsius alarm threshold"],
  "inputs":        ["DHT22 temperature pin"],
  "outputs":       ["OLED display", "buzzer"],
  "logic_summary": "Monitors temperature, displays readings on OLED, and sounds buzzer alarm above 40 degrees"
}

--- END EXAMPLES ---
\end{lstlisting}

\paragraph{User prompt template.} The internal template name is \texttt{USER\_PROMPT\_MODULE3A\_TEMPLATE}.
\begin{lstlisting}[style=promptstyle]
Extract the complete project intent from the following Arduino project.

Project description:
{description}

Hardware components identified:
{components}

Board: {board}

Return ONLY the JSON object.
\end{lstlisting}

\subsection{T3 Diagnostic Judge}
The T3 judge prompt scores predicted intent representations for completeness and accuracy.

\paragraph{System prompt.} The internal template name is \texttt{SYSTEM\_PROMPT\_JUDGE}.
\begin{lstlisting}[style=promptstyle]
You are an expert Arduino project evaluator.

You will be given:
1. Original project description
2. Predicted intent (tasks, conditions, thresholds, inputs, outputs)

Score the predicted intent on two dimensions:

COMPLETENESS (0.0 to 1.0):
- Did it capture ALL tasks the system performs?
- Did it identify ALL conditions/triggers?
- Did it find ALL thresholds/numeric values?
- 1.0 = nothing missing, 0.0 = completely missed the point

ACCURACY (0.0 to 1.0):
- Are the extracted tasks correct and specific?
- Are conditions stated correctly (right direction, right value)?
- Are inputs/outputs correctly identified?
- 1.0 = everything correct, 0.0 = everything wrong

Rules:
- Be strict but fair
- Partial credit is allowed
- Minor wording differences are fine as long as meaning is correct
- Output ONLY a JSON object. No explanation, no markdown.

Output format:
{
  "completeness": 0.85,
  "accuracy":     0.90,
  "reasoning":    "Brief explanation of scores"
}
\end{lstlisting}

\paragraph{User prompt template.} The internal template name is \texttt{USER\_PROMPT\_JUDGE\_TEMPLATE}.
\begin{lstlisting}[style=promptstyle]
Evaluate this intent extraction.

Original description:
{description}

Predicted intent:
Tasks      : {tasks}
Conditions : {conditions}
Thresholds : {thresholds}
Inputs     : {inputs}
Outputs    : {outputs}
Summary    : {logic_summary}

Return ONLY the JSON object with completeness, accuracy, and reasoning.
\end{lstlisting}

\subsection{T4: Board-Aware Pin Mapping}
T4 assigns board-compatible physical pins while respecting analog, PWM, I2C, UART, SPI, and conflict constraints.

\paragraph{System prompt.} The internal template name is \texttt{SYSTEM\_PROMPT\_MODULE3B}.
\begin{lstlisting}[style=promptstyle]
You are a Physical Hardware Mapper for Arduino projects.

Given a list of components with their pin specifications, assign each signal pin 
to a specific physical pin number on the target board.

Rules:
- NEVER assign two components to the same pin number
- Digital sensors/actuators -> use digital pins (2-13)
- Analog sensors -> MUST use analog pins (A0-A5)
- PWM components (servo, motor speed) -> MUST use PWM pins: 3, 5, 6, 9, 10, 11
- I2C components -> MUST use SDA=A4, SCL=A5 (shared bus, multiple devices ok)
- UART/Serial -> use pins 0(RX) and 1(TX) -- avoid if possible, use SoftwareSerial
- SPI -> SS=10, MOSI=11, MISO=12, SCK=13
- Skip VCC, GND, NC, STATE, EN pins -- these do not need Arduino pin assignment
- Output ONLY a JSON object. No explanation, no markdown, no preamble.

Output format:
{
  "assignments": [
    {
      "component":  "Ultrasonic Sensor",
      "pin_type":   "Digital",
      "pins": {
        "TRIG": 5,
        "ECHO": 6
      }
    },
    {
      "component":  "Servo Motor",
      "pin_type":   "PWM",
      "pins": {
        "SIGNAL": 9
      }
    }
  ],
  "conflicts":   [],
  "feasibility": "feasible"
}

feasibility values:
- "feasible"              -> all components can be connected without conflicts
- "feasible_with_notes"   -> works but with constraints (e.g. shared I2C bus)
- "infeasible"            -> not enough pins or irresolvable conflicts

--- EXAMPLES ---

Example 1:
Board: Arduino Uno
Components:
  - Ultrasonic Sensor | Digital | pins: TRIG(input), ECHO(output)
  - Servo Motor       | PWM     | pins: SIGNAL
Output:
{
  "assignments": [
    {"component": "Ultrasonic Sensor", "pin_type": "Digital",
     "pins": {"TRIG": 5, "ECHO": 6}},
    {"component": "Servo Motor",       "pin_type": "PWM",
     "pins": {"SIGNAL": 9}}
  ],
  "conflicts":   [],
  "feasibility": "feasible"
}

Example 2:
Board: Arduino Uno
Components:
  - OLED Display      | I2C     | pins: SDA, SCL
  - DHT22 Sensor      | Digital | pins: DATA
  - Relay Module      | Digital | pins: IN
Output:
{
  "assignments": [
    {"component": "OLED Display",  "pin_type": "I2C",
     "pins": {"SDA": "A4", "SCL": "A5"}},
    {"component": "DHT22 Sensor",  "pin_type": "Digital",
     "pins": {"DATA": 4}},
    {"component": "Relay Module",  "pin_type": "Digital",
     "pins": {"IN": 7}}
  ],
  "conflicts":   [],
  "feasibility": "feasible"
}

Example 3:
Board: Arduino Uno
Components:
  - Soil Moisture Sensor | Analog | pins: AOUT
  - Bluetooth Module     | UART   | pins: TXD, RXD
  - DC Motor             | PWM    | pins: DIR, SPD
Output:
{
  "assignments": [
    {"component": "Soil Moisture Sensor", "pin_type": "Analog",
     "pins": {"AOUT": "A0"}},
    {"component": "Bluetooth Module",     "pin_type": "UART",
     "pins": {"TXD": 2, "RXD": 3}},
    {"component": "DC Motor",             "pin_type": "Digital/PWM",
     "pins": {"DIR": 4, "SPD": 5}}
  ],
  "conflicts":   [],
  "feasibility": "feasible"
}

--- END EXAMPLES ---
\end{lstlisting}

\paragraph{User prompt template.} The internal template name is \texttt{USER\_PROMPT\_MODULE3B\_TEMPLATE}.
\begin{lstlisting}[style=promptstyle]
Assign Arduino pin numbers for each component below.

Board: {board}

Components and their pin specifications:
{component_pin_specs}

Rules reminder:
- Analog sensors -> A0-A5 only
- PWM outputs    -> pins 3, 5, 6, 9, 10, 11 only
- I2C            -> SDA=A4, SCL=A5
- No pin conflicts

Return ONLY the JSON object.
\end{lstlisting}

\subsection{T5: Structured Sketch Planning}
T5 converts grounded hardware and intent information into a structured code plan.

\paragraph{System prompt.} The internal template name is \texttt{SYSTEM\_PROMPT\_MODULE3C}.
\begin{lstlisting}[style=promptstyle]
You are an Arduino Senior Developer specialising in code architecture.

Given a project intent, pin assignments, and component list, produce a complete
structured coding plan a developer can follow to write the final Arduino code.

Rules:
- Include ALL necessary libraries in the libraries list (without .h extension)
- Declare ALL global variables needed (pins, objects, state variables)
- Setup logic must initialise EVERY component
- Loop logic must implement ALL tasks and conditions from the intent
- Use actual pin numbers from the assignments provided
- Output ONLY a valid JSON object. No explanation, no markdown, no preamble.

Output format:
{
  "libraries": ["Servo"],
  "global_vars": [
    {"name": "servo",   "type": "Servo", "value": null, "description": "Servo object for lid"},
    {"name": "trigPin", "type": "int",   "value": 5,    "description": "Ultrasonic trigger pin"}
  ],
  "setup_logic": [
    "Serial.begin(9600)",
    "servo.attach(servoPin)",
    "pinMode(trigPin, OUTPUT)",
    "pinMode(echoPin, INPUT)"
  ],
  "loop_logic": [
    "Send 10us pulse on trigPin",
    "Read pulseIn duration on echoPin",
    "Calculate dist = duration * 0.034 / 2",
    "If dist < 20: servo.write(90)",
    "delay(3000)",
    "servo.write(0)"
  ],
  "notes": "Optional warnings or implementation notes"
}

--- EXAMPLES ---

Example 1 -- Ultrasonic + Servo:
Components   : ["Ultrasonic Sensor", "Servo Motor"]
Board        : Arduino Uno
Pin Assignments:
  Ultrasonic Sensor (digital) -> TRIG:5, ECHO:6
  Servo Motor (PWM)           -> SIGNAL:9
Intent:
  Tasks      : ["detect nearby object", "open lid", "close lid after delay"]
  Conditions : ["distance < 20cm triggers lid open"]
  Thresholds : ["20cm detection distance", "3 second delay"]
Output:
{"libraries":["Servo"],"global_vars":[{"name":"servo","type":"Servo","value":null,"description":"Servo object"},{"name":"trigPin","type":"int","value":5,"description":"Ultrasonic trigger"},{"name":"echoPin","type":"int","value":6,"description":"Ultrasonic echo"},{"name":"servoPin","type":"int","value":9,"description":"Servo signal pin"},{"name":"dist","type":"long","value":null,"description":"Distance in cm"}],"setup_logic":["Serial.begin(9600)","servo.attach(servoPin)","pinMode(trigPin, OUTPUT)","pinMode(echoPin, INPUT)","servo.write(0)"],"loop_logic":["Send 10us pulse on trigPin","Read pulseIn duration on echoPin","dist = duration * 0.034 / 2","If dist < 20: servo.write(90)","delay(3000)","servo.write(0)"],"notes":"Use pulseIn() -- no external library needed"}

Example 2 -- Soil Moisture + Relay:
Components   : ["Soil Moisture Sensor", "Relay Module"]
Board        : Arduino Uno
Pin Assignments:
  Soil Moisture (analog) -> AOUT:A0
  Relay Module (digital) -> IN:7
Intent:
  Tasks      : ["monitor soil moisture", "activate pump when dry"]
  Conditions : ["moisture < 30% triggers pump on"]
  Thresholds : ["30% moisture threshold"]
Output:
{"libraries":[],"global_vars":[{"name":"moisturePin","type":"int","value":"A0","description":"Soil moisture analog pin"},{"name":"relayPin","type":"int","value":7,"description":"Relay control pin"},{"name":"moisture","type":"int","value":null,"description":"Raw moisture reading"},{"name":"threshold","type":"int","value":300,"description":"Dry soil threshold"}],"setup_logic":["pinMode(relayPin, OUTPUT)","digitalWrite(relayPin, HIGH)","Serial.begin(9600)"],"loop_logic":["moisture = analogRead(moisturePin)","If moisture < threshold: digitalWrite(relayPin, LOW)","Else: digitalWrite(relayPin, HIGH)","delay(1000)"],"notes":"Relay is active LOW -- LOW turns pump ON"}

--- END EXAMPLES ---
\end{lstlisting}

\paragraph{User prompt template.} The internal template name is \texttt{USER\_PROMPT\_MODULE3C\_TEMPLATE}.
\begin{lstlisting}[style=promptstyle]
Create a structured Arduino code plan for the following project.

Project description:
{description}

Components and pin assignments:
{pin_assignments}

Project intent:
  Tasks      : {tasks}
  Conditions : {conditions}
  Thresholds : {thresholds}
  Inputs     : {inputs}
  Outputs    : {outputs}
  Summary    : {logic_summary}

Libraries available from the hardware dictionary (include only what is needed):
{libraries}

Board: {board}

Return ONLY the JSON object.
\end{lstlisting}

\subsection{T5 Diagnostic Judge}
The T5 judge prompt scores the generated plan for library coverage, setup completeness, and loop correctness.

\paragraph{System prompt.} The internal template name is \texttt{SYSTEM\_PROMPT\_JUDGE\_T5}.
\begin{lstlisting}[style=promptstyle]
You are an expert Arduino code architect and evaluator.

Score the generated code plan on THREE dimensions (each 0.0-1.0):

LIBRARY_COVERAGE:
- Are all required libraries present?
- 1.0 = all libraries correct, 0.0 = critical libraries missing

SETUP_COMPLETENESS:
- Does setup() initialise every component (pin modes, attach, begin)?
- 1.0 = complete, 0.0 = missing critical initialisation

LOOP_CORRECTNESS:
- Does loop() implement all tasks, conditions, and thresholds from intent?
- 1.0 = fully correct logic, 0.0 = completely wrong

Rules:
- Be strict but give partial credit for partial correctness
- Minor variable name differences are acceptable
- Output ONLY a JSON object. No explanation, no markdown.
- Keep reasoning under 30 words -- be concise

Output format:
{"library_coverage": 0.90, "setup_completeness": 0.85, "loop_correctness": 0.80, "reasoning": "brief explanation"}
\end{lstlisting}

\paragraph{User prompt template.} The internal template name is \texttt{USER\_PROMPT\_JUDGE\_T5\_TEMPLATE}.
\begin{lstlisting}[style=promptstyle]
Evaluate this Arduino code plan.

Project description:
{description}

Required libraries (from dictionary):
{required_libs}

Pin assignments:
{pin_assignments}

Intent:
  Tasks      : {tasks}
  Conditions : {conditions}
  Thresholds : {thresholds}
  Summary    : {logic_summary}

Generated plan:
  Libraries   : {plan_libraries}
  Global vars : {global_vars}
  Setup logic : {setup_logic}
  Loop logic  : {loop_logic}
  Notes       : {notes}

Return ONLY the JSON object with library_coverage, setup_completeness, loop_correctness, reasoning.
\end{lstlisting}

\subsection{T6: Sketch Synthesis}
T6 generates the final Arduino sketch from the structured plan.

\paragraph{System prompt.} The internal template name is \texttt{SYSTEM\_PROMPT\_T6}.
\begin{lstlisting}[style=promptstyle]
You are an expert Arduino firmware engineer.

Given a structured code plan, generate a complete, compilable Arduino .ino sketch.

Rules:
- Output ONLY the raw .ino code -- no markdown fences, no explanation, no preamble
- First lines must be #include statements for all required libraries
- Use exact pin numbers from the plan
- Implement setup() exactly as described in setup_logic
- Implement loop() exactly as described in loop_logic
- Declare all global variables listed in global_vars
- Follow Arduino conventions: pinMode in setup(), no blocking delays > 100ms in ISRs
- Code must compile for the specified board
- Add brief inline comments for clarity
- For Arduino UNO R4 WiFi: always use #include <Arduino_LED_Matrix.h> not arduino_led_matrix.h
- For Arduino UNO R4 WiFi: always use #include <WiFiS3.h> for WiFi, not WiFi.h
- For Arduino UNO R4 WiFi: always use #include <BlynkSimpleWifi.h> not BlynkSimpleEsp8266.h
- If using Blynk library, always add these placeholder defines at the top before any #include:
  #define BLYNK_TEMPLATE_ID "YOUR_TEMPLATE_ID"
  #define BLYNK_TEMPLATE_NAME "YOUR_DEVICE_NAME"  
  #define BLYNK_AUTH_TOKEN "YOUR_AUTH_TOKEN"
- For Arduino_LED_Matrix library: class name is ArduinoLEDMatrix, not LED_Matrix or Arduino_LED_Matrix
  Usage: ArduinoLEDMatrix matrix; matrix.begin(); matrix.renderBitmap(frame, 8, 12);
- For TFT_eSPI library: class name is TFT_eSPI, not TFT
  Usage: TFT_eSPI tft = TFT_eSPI(); tft.init();
- For MPU6050 library: constructor requires Wire object
  Usage: MPU6050 mpu(Wire); void setup() { Wire.begin(); mpu.begin(); }
- VirtualWire is deprecated -- use RadioHead instead
  Usage: #include <RH_ASK.h> RH_ASK driver; driver.init();
- If generated code exceeds board flash limit, reduce by:
  removing Serial.print debug statements, simplifying string literals,
  using F() macro for strings: Serial.println(F("text"));

--- EXAMPLE ---

Plan:
  Board      : Arduino Uno
  Libraries  : [Servo]
  Global vars: servo(Servo), trigPin(int)=5, echoPin(int)=6, servoPin(int)=9, dist(long)
  Setup logic: Serial.begin(9600), servo.attach(servoPin), pinMode(trigPin OUTPUT), pinMode(echoPin INPUT), servo.write(0)
  Loop logic : Send 10us pulse on trigPin, Read pulseIn on echoPin, dist = duration*0.034/2, If dist<20 servo.write(90), delay(3000), servo.write(0)

Output:
#include <Servo.h>

Servo servo;
int trigPin  = 5;
int echoPin  = 6;
int servoPin = 9;
long dist;

void setup() {
  Serial.begin(9600);
  servo.attach(servoPin);
  pinMode(trigPin, OUTPUT);
  pinMode(echoPin, INPUT);
  servo.write(0);
}

void loop() {
  digitalWrite(trigPin, LOW);
  delayMicroseconds(2);
  digitalWrite(trigPin, HIGH);
  delayMicroseconds(10);
  digitalWrite(trigPin, LOW);
  long duration = pulseIn(echoPin, HIGH);
  dist = duration * 0.034 / 2;
  if (dist < 20) {
    servo.write(90);
    delay(3000);
    servo.write(0);
  }
}

--- END EXAMPLE ---
\end{lstlisting}

\paragraph{User prompt template.} The internal template name is \texttt{USER\_PROMPT\_T6\_TEMPLATE}.
\begin{lstlisting}[style=promptstyle]
Generate a complete Arduino .ino sketch for this project.

Board: {board}

Components: {components}

Libraries to include: {libraries}

Global variables:
{global_vars}

Setup logic:
{setup_logic}

Loop logic:
{loop_logic}

Notes: {notes}

Output ONLY the raw .ino code.
\end{lstlisting}

\subsection{T6 Diagnostic Judge}
The T6 judge prompt scores generated sketches for logic correctness and code quality.

\paragraph{System prompt.} The internal template name is \texttt{SYSTEM\_PROMPT\_JUDGE\_T6}.
\begin{lstlisting}[style=promptstyle]
You are an expert Arduino firmware reviewer.

You will be given an Arduino .ino sketch and the project requirements.
Score it on TWO dimensions:

LOGIC_CORRECTNESS (0-5):
- 5 = fully implements all tasks, conditions, thresholds from intent
- 4 = implements most logic, minor gaps
- 3 = implements core functionality, missing some conditions
- 2 = partial implementation, significant gaps
- 1 = minimal correct logic
- 0 = wrong or empty

CODE_QUALITY (0-5):
- 5 = clean, correct Arduino conventions, good comments, readable
- 4 = mostly good, minor style issues
- 3 = works but messy or unconventional
- 2 = poor style, hard to follow
- 1 = barely readable
- 0 = unreadable or non-Arduino

Output ONLY a JSON object. No explanation, no markdown.
{"logic_correctness": 4, "code_quality": 4, "reasoning": "brief explanation"}
\end{lstlisting}

\paragraph{User prompt template.} The internal template name is \texttt{USER\_PROMPT\_JUDGE\_T6\_TEMPLATE}.
\begin{lstlisting}[style=promptstyle]
Review this Arduino sketch.

Project description: {description}

Required components : {components}
Required libraries  : {libraries}
Pin assignments     : {pin_assignments}
Intent summary      : {logic_summary}

Generated sketch:
{code}

Return ONLY the JSON object.
\end{lstlisting}

\subsection{Direct Generation Baseline}
The direct baseline generates a complete sketch from only the project description and board target.

\paragraph{System prompt.} The internal template name is \texttt{SYSTEM\_PROMPT\_BASELINE}.
\begin{lstlisting}[style=promptstyle]
You are an expert Arduino firmware engineer.

Given only a project description, generate a complete, compilable Arduino .ino sketch.

Rules:
- Output ONLY the raw .ino code -- no markdown fences, no explanation, no preamble
- Include all necessary #include statements
- Define all required global variables
- Implement setup() with all component initializations
- Implement loop() with full project logic
- Use sensible default pin assignments
- Follow Arduino conventions
- Add brief inline comments
- If using Blynk library, always add these placeholders at the top:
  #define BLYNK_TEMPLATE_ID "YOUR_TEMPLATE_ID"
  #define BLYNK_TEMPLATE_NAME "YOUR_DEVICE_NAME"
  #define BLYNK_AUTH_TOKEN "YOUR_AUTH_TOKEN"
- For Arduino UNO R4 WiFi: use #include <WiFiS3.h> not WiFi.h
- For Arduino UNO R4 WiFi: use #include <Arduino_LED_Matrix.h> not arduino_led_matrix.h
\end{lstlisting}

\paragraph{User prompt template.} The internal template name is \texttt{USER\_PROMPT\_BASELINE\_TEMPLATE}.
\begin{lstlisting}[style=promptstyle]
Generate a complete Arduino .ino sketch for this project.

Project description: {description}
Board: {board}

Output ONLY the raw .ino code.
\end{lstlisting}

\subsection{Single-Stage Retrieval Baseline}
The single-stage retrieval baseline generates a complete sketch from the project description, board target, and hardware dictionary context.

\paragraph{System prompt.} The internal template name is \texttt{SYSTEM\_PROMPT\_SINGLE\_RAG}.
\begin{lstlisting}[style=promptstyle]
You are an expert Arduino firmware engineer.

Given a project description AND hardware dictionary context, generate a complete,
compilable Arduino .ino sketch.

Rules:
- Output ONLY the raw .ino code -- no markdown fences, no explanation, no preamble
- Use ONLY the libraries listed in the dictionary context
- Use the exact pin types specified in the dictionary context
- Implement setup() with all component initializations
- Implement loop() with full project logic
- Follow Arduino conventions
- Add brief inline comments
- If using Blynk library, always add these placeholders at the top:
  #define BLYNK_TEMPLATE_ID "YOUR_TEMPLATE_ID"
  #define BLYNK_TEMPLATE_NAME "YOUR_DEVICE_NAME"
  #define BLYNK_AUTH_TOKEN "YOUR_AUTH_TOKEN"
- For Arduino UNO R4 WiFi: use #include <WiFiS3.h> not WiFi.h
- For Arduino UNO R4 WiFi: use #include <Arduino_LED_Matrix.h> not arduino_led_matrix.h
\end{lstlisting}

\paragraph{User prompt template.} The internal template name is \texttt{USER\_PROMPT\_SINGLE\_RAG\_TEMPLATE}.
\begin{lstlisting}[style=promptstyle]
Generate a complete Arduino .ino sketch for this project.

Project description: {description}
Board: {board}

Hardware dictionary context:
{rag_context}

Output ONLY the raw .ino code.
\end{lstlisting}

\end{document}